\documentclass[reprint,
superscriptaddress,
 amsmath,amssymb, aps,
 pra
]{revtex4-2}
\usepackage{graphicx}
\usepackage{subfigure}
\usepackage{dcolumn}
\usepackage{bm}
\usepackage{amsmath}
\usepackage{amsthm}
\usepackage{xcolor}
\usepackage{ulem}
\usepackage{pifont}
\usepackage{textcomp}
\usepackage[colorlinks, linkcolor = cyan, anchorcolor = blue, citecolor = magenta]{hyperref}
\usepackage{amsfonts}
\usepackage{dsfont}
\usepackage{mathrsfs}
\usepackage{mathtools}

\usepackage{graphicx,accents}

\makeatletter
\DeclareRobustCommand{\cev}[1]{%
  \mathpalette\do@cev{#1}%
}
\newcommand{\do@cev}[2]{%
  \fix@cev{#1}{+}%
  \reflectbox{$\m@th#1\vec{\reflectbox{$\fix@cev{#1}{-}\m@th#1#2\fix@cev{#1}{+}$}}$}%
  \fix@cev{#1}{-}%
}
\newcommand{\fix@cev}[2]{%
  \ifx#1\displaystyle
    \mkern#23mu
  \else
    \ifx#1\textstyle
      \mkern#23mu
    \else
      \ifx#1\scriptstyle
        \mkern#22mu
      \else
        \mkern#22mu
      \fi
    \fi
  \fi
}

\makeatother

\newtheorem{thm}{Theorem}
\newtheorem{lem}[thm]{Lemma}
\newtheorem{cor}[thm]{Corollary}
\newtheorem{prop}[thm]{Proposition}

\theoremstyle{definition}
\newtheorem{defn}{Definition}
\newtheorem{example}{Example}
\newcommand{\bx}{\begin{example}}
\newcommand{\ex}{\end{example}}

\newcommand{\F}{\mathbb{F}}
\newcommand{\Tr}{\operatorname{tr}}

\usepackage{fontspec}

\begin{document}
\preprint{APS/123-QED}

\title{All Entangled State are Useful in Symmetric Prepare-and-Measure Scenarios}

\date{\today}

\author{Zhen Wu}
\affiliation{School of Mathematics and Statistics, Hainan University, Haikou, Hainan Province, 570228, China}
\affiliation{Key Laboratory of Engineering Modeling and Statistical Computation of Hainan Province, Hainan University, Haikou 570228, China}
\author{Si-Qi Zhou}
\email{zhousq9@mail.sysu.edu.cn}
\affiliation{School of Computer Science and Engineering, Sun Yat-sen University, Guangzhou, 510006, China}

\begin{abstract}

       
    Entanglement is a fundamental resource in quantum information, enabling operational advantages in various information-processing tasks. To characterize the operational usefulness of entanglement in symmetric prepare-and-measure scenarios, we consider a class of games with prescribed receiver measurements (measurement-fixed games). We prove that the optimal score of one quantum state is no lower than that of another in every measurement-fixed game if and only if the latter can be obtained from the former by local operations and shared randomness (LOSR). Consequently, all fully separable states attain the same optimal score in any given measurement-fixed game, whereas every entangled state strictly outperforms all fully separable states in at least one such game. 
    We further establish the conjectured optimal separable score of $2/(d+1)$ for a particular prepare-and-measure game in every odd prime dimension $d$, even when the receiver's measurements are optimized. This bound, together with an existing entanglement-assisted strategy, shows that the game detects all entangled isotropic states in these dimensions. Our results show that LOSR convertibility governs the relative usefulness of quantum states in symmetric prepare-and-measure scenarios with prescribed receiver measurements.
\end{abstract}

\maketitle


\paragraph*{Introduction.}


Entanglement, one of the most distinctive features of quantum theory, serves as a fundamental resource for a wide range of quantum information tasks, including quantum teleportation~\cite{Teleport93,Teleport17}, superdense coding~\cite{SuperdenseCode92,SuperdenseCode96,SuperdenseCode18}, quantum cryptography~\cite{E91,BBM92,QKD}, and quantum metrology~\cite{Metrology1,Metrology2,Metrology3,MetroRev_APR}, among others~\cite{ChanDiscrimination,EntanglementRMP,EntPhysReport,AOP,NRP,QC_JPA,SDP_RMP}. The operational usefulness of entanglement, however, is task dependent. Entanglement alone does not guarantee an advantage over separable states in a given physical setting. Certain entangled states admit local hidden-variable models for entire classes of local measurements and thus exhibit no Bell nonlocality under those measurements~\cite{BoundEntangledState,BoundEn1,BellnonlocalRMP}. Nor is entanglement necessarily distillable, as evidenced by the existence of bound-entangled states~\cite{BoundEn2}. Is there nevertheless, for every entangled state, a quantum information task in which it outperforms all separable states?


One way to address this question is through prepare-and-measure scenarios, in which a physical system is prepared according to a classical input and subsequently measured to yield a classical outcome~\cite{ReviewPM1,ReviewPM2}. The performance of a protocol can be quantified by a linear functional of the resulting statistics and optimized over the admissible preparation and measurement strategies. Such scenarios have been extensively studied in the context of quantum foundations, quantum advantages in random access codes~\cite{RAC1,RAC2,RAC3}, and the certification of quantum resources in device-independent and semi-device-independent settings~\cite{DI1,DI2,DI3,DI4}. What remains to be understood is whether shared entanglement, irrespective of its particular form, can always provide an operational advantage in prepare-and-measure scenarios.


Geometrically, entanglement is characterized by the separation of a quantum state from the convex set of separable states through an entanglement witness~\cite{Witness}. Such a separation, however, need not have an immediate operational interpretation in a given physical setting. The problem is to realize this separation as a performance advantage in a prepare-and-measure task subject to the prescribed physical constraints. Although such advantages have been demonstrated for particular classes of entangled states~\cite{GamePRXQuantum}, including bound-entangled states~\cite{BoundEntPRL}, their existence for arbitrary entangled states has yet to be established in this setting.

In this Letter, we resolve this question by establishing an equivalence between the ordering of quantum states induced by symmetric prepare-and-measure games with prescribed receiver measurements (measurement-fixed games) and their convertibility under local operations and shared randomness (LOSR). Our main result is that a bipartite state is at least as useful as another in every measurement-fixed game if and only if the latter can be obtained from the former by an LOSR channel. As a consequence, all bipartite separable states attain the same optimal score in any given game, whereas for every entangled state there exists a game in which it achieves a strictly higher score than any separable state. For a particular prepare-and-measure task, we determine the optimal score attainable by separable states in every odd prime dimension, thus settling the conjecture of Ref.~\cite{GamePRXQuantum}. We also extend our analysis to multipartite systems and show that the resulting operational preorder cannot be inferred solely from the degree of separability. These results identify LOSR convertibility as the operational preorder underlying the usefulness of entanglement in prepare-and-measure scenarios.

\paragraph*{Symmetric Prepare-and-Measure Scenario.} 

Suppose that Alice and Bob share a bipartite quantum state $\rho_{AB}\in S(\mathcal{H}_A\otimes\mathcal{H}_B)$, where $S(\mathcal{H})$ denotes the set of quantum states on a finite-dimensional Hilbert space $\mathcal{H}$. They independently choose private indices $x$ and $y$ according to probability distributions $p_A(x)$ and $p_B(y)$, respectively, and then apply local completely positive and trace-preserving (CPTP) maps $\mathcal{E}_x\in\mathcal{C}(A\to C_1)$ and $\mathcal{F}_y\in\mathcal{C}(B\to C_2)$ to their respective subsystems.
Here, $\mathcal{C}(A\to C_1)$ and $\mathcal{C}(B\to C_2)$ denote the respective sets of quantum channels, with output systems $C_1$ and $C_2$ assumed to have the same dimension. Independently, Charlie chooses an index $z$ according to a probability distribution $p_C(z)$ and performs a positive-operator-valued measure (POVM) $\{M_{o|z}\}_o$ on the joint output state, as shown in Fig.~\ref{Figure1}. The conditional probability of obtaining outcome $o$, given $x$, $y$, and $z$, is
\begin{equation}\label{CondPro}
p(o|x,y,z)
=\operatorname{tr}\left[
\bigl(\mathcal{E}_x\otimes\mathcal{F}_y\bigr)
(\rho_{AB})M_{o|z}
\right].
\end{equation}
These correlations depend on the shared state and the local operations, and may therefore reveal its entanglement. Motivated by this observation, we introduce a class of measurement-fixed games to investigate the operational usefulness of entanglement in prepare-and-measure scenarios.

\begin{defn}[Prepare-and-measure tasks and games] 
A prepare-and-measure task \(\mathcal G\) specifies the finite input sets \(\mathcal X,\mathcal Y,\mathcal Z\), the output set \(\mathcal O\), the input distributions \(p_A,p_B,p_C\), the message systems \(C_1,C_2\), and a payoff function \(\mathscr P:\mathcal X\times\mathcal Y\times\mathcal Z\times\mathcal O\to\mathbb R\). Let \(\mathfrak M(\mathcal G)\) denote the set of all POVM families \(\mathbb M=\{M_{o|z}\}_{o\in\mathcal O,z\in\mathcal Z}\) on \(C_1\otimes C_2\), with one POVM for each \(z\in\mathcal Z\). A measurement-fixed game \((\mathcal G,\mathbb M)\) consists of the task \(\mathcal G\) and a specified measurement family \(\mathbb M\in\mathfrak M(\mathcal G)\). Each round with inputs $(x,y,z)$ and outcome $o$ yields a score $\mathscr{P}(x,y,z,o)$. 
\end{defn}

In contrast to the binary win-or-lose formulation of nonlocal games, we allow arbitrary real-valued payoff functions, thereby accommodating more general scoring rules.

Given a shared state $\rho_{AB}$, Alice and Bob seek to maximize their expected score in $(\mathcal{G},\mathbb{M})$. Their local strategies are specified by quantum channel ensembles 
$
\mathcal{E}=\{p_A(x),\mathcal{E}_x\},
\,
\mathcal{F}=\{p_B(y),\mathcal{F}_y\}.
$
The optimal expected score is given by 
\begin{equation}\label{Score}
\begin{aligned}
\mathscr{S}_{\mathcal{G},\mathbb{M}}(\rho_{AB})
=\max_{\mathcal{E},\mathcal{F}}
& \sum_{x,y,z,o}
p_A(x)p_B(y)p_C(z)\\
&\times p(o|x,y,z) \, 
\mathscr{P}(x,y,z,o),
\end{aligned}
\end{equation}
where \(p(o|x,y,z)\) is given by Eq.~\eqref{CondPro}, and the maximization runs over all admissible local channel ensembles. The optimal score \(\mathscr{S}_{\mathcal{G},\mathbb M}(\rho_{AB})\) induces a preorder on bipartite quantum states. For a given measurement-fixed game $(\mathcal{G},\mathbb{M})$, we write $\rho_{AB}\succeq_{\mathcal{G},\mathbb{M}}\sigma_{A'B'}$ if $\mathscr{S}_{\mathcal{G},\mathbb{M}}(\rho_{AB}) \geq \mathscr{S}_{\mathcal{G},\mathbb{M}}(\sigma_{A'B'})$. Of particular interest is the preorder on bipartite states defined by requiring this relation to hold for all measurement-fixed games.

\begin{figure}
\begin{center}
\includegraphics[width=0.5\textwidth]{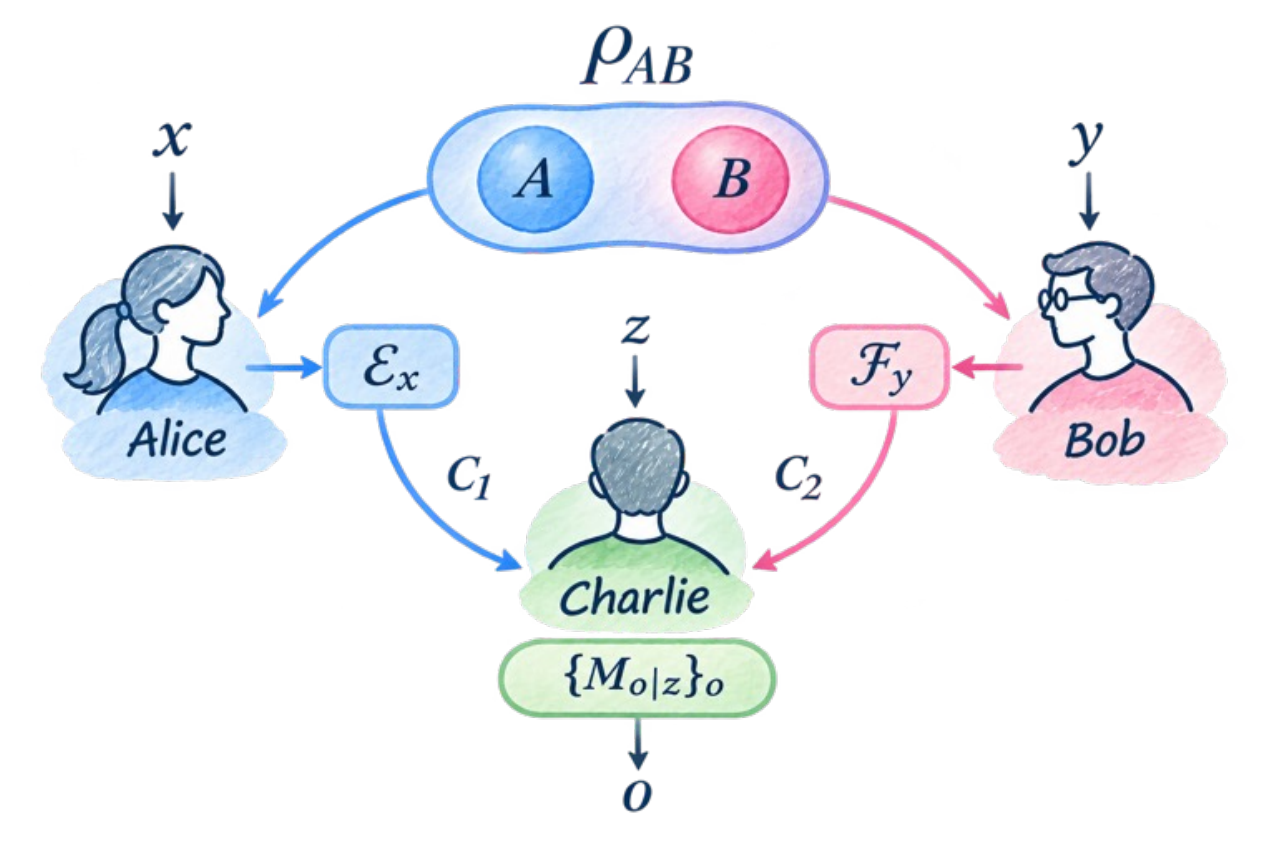}
\end{center}
\caption{
Symmetric prepare-and-measure scenario. Alice and Bob preshare a bipartite quantum state $\rho_{AB}$. According to their respective private classical inputs $x$ and $y$, they apply local quantum channels $\mathcal{E}_x$ and $\mathcal{F}_y$ and send the resulting systems $C_1$ and $C_2$ to Charlie. Charlie independently chooses a measurement setting $z$ and performs the corresponding joint POVM $\{M_{o|z}\}_o$ to obtain an outcome $o$.
}\label{Figure1}
\end{figure}

\begin{defn}
Let $\rho_{AB}\in S(\mathcal{H}_A\otimes\mathcal{H}_B)$ and $\sigma_{A'B'}\in S(\mathcal{H}_{A'}\otimes\mathcal{H}_{B'})$ be two bipartite states. We say that $\rho_{AB}$ is at least as useful as $\sigma_{A'B'}$ in all measurement-fixed games, and write $\rho_{AB}\succeq\sigma_{A'B'}$, if and only if $\mathscr{S}_{\mathcal{G},\mathbb{M}}(\rho_{AB}) \geq \mathscr{S}_{\mathcal{G},\mathbb{M}}(\sigma_{A'B'})$ for every measurement-fixed game $(\mathcal{G},\mathbb{M})$.
\end{defn}


The preorder defined above captures the relative usefulness of bipartite quantum states in prepare-and-measure scenarios. As Alice and Bob are allowed to perform local quantum operations assisted by shared randomness but cannot communicate with each other, the admissible transformations of their shared state are described by local operations and shared randomness (LOSR). It is therefore natural to ask how this preorder relates to state convertibility under LOSR.

\paragraph*{Local operations and shared randomness.} 

LOSR channels constitute a subclass of local operations and classical communication (LOCC) channels implementable using only local quantum operations and shared randomness, without communication between the parties. In the bipartite setting, an LOSR channel $\mathcal{L}\in\mathcal{C}(AB\to A'B')$ takes the form $\mathcal{L}=\sum_ip(i)\,\mathcal{E}_i\otimes\mathcal{F}_i$, where $\{p(i)\}$ is a probability distribution, and $\mathcal{E}_i\in\mathcal{C}(A\to A')$ and $\mathcal{F}_i\in\mathcal{C}(B\to B')$ are local quantum channels. LOSR convertibility provides another way of ordering bipartite quantum states.

\begin{defn}[\cite{Buscemi}]
Let $\rho_{AB}\in S(\mathcal{H}_A\otimes\mathcal{H}_B)$ and $\sigma_{A'B'}\in S(\mathcal{H}_{A'}\otimes\mathcal{H}_{B'})$ be two bipartite states. We say that $\rho_{AB}$ is LOSR sufficient for $\sigma_{A'B'}$, and write $\rho_{AB}\hookrightarrow\sigma_{A'B'}$, if there exists an LOSR channel $\mathcal{L}\in\mathcal{C}(AB\to A'B')$ such that $\mathcal{L}(\rho_{AB})=\sigma_{A'B'}$.
\end{defn}

As shown in Ref.~\cite{Buscemi}, every bipartite state is LOSR sufficient for any separable state. Indeed, given a separable state $\sigma_{A'B'}=\sum_i p(i)\,\sigma_{A'}^i\otimes\sigma_{B'}^i$, consider the local discard-and-prepare channels $\mathcal{E}_i(\rho_A)=\operatorname{tr}(\rho_A)\,\sigma_{A'}^i, \,\mathcal{F}_i(\rho_B)=\operatorname{tr}(\rho_B)\,\sigma_{B'}^i$. The LOSR channel $\mathcal{L}=\sum_i p(i)\,\mathcal{E}_i\otimes\mathcal{F}_i$ maps any bipartite input state to \(\sigma_{A'B'}\). The optimal score in any measurement-fixed game is nonincreasing under LOSR transformations. In other words, $\rho_{AB}\hookrightarrow\sigma_{A'B'}$ implies $\rho_{AB}\succeq\sigma_{A'B'}$. To see this, consider an arbitrary measurement-fixed game $(\mathcal{G},\mathbb{M})$ and write $\sigma_{A'B'}=\sum_i p(i) \bigl(\mathcal{E}_i\otimes\mathcal{F}_i\bigr)(\rho_{AB})$. For each $i$, the channels $\mathcal{E}_i$ and $\mathcal{F}_i$ can be absorbed into Alice's and Bob's respective local strategies, so that
$$
\mathscr{S}_{\mathcal{G},\mathbb{M}}(\rho_{AB})
\geq
\mathscr{S}_{\mathcal{G},\mathbb{M}}\left(
(\mathcal{E}_i\otimes\mathcal{F}_i)(\rho_{AB})
\right).
$$
Since $\mathscr{S}_{\mathcal{G},\mathbb{M}}$ is the maximum of functions linear in the shared state, it is convex. Consequently,
$$
\begin{aligned}
\mathscr{S}_{\mathcal{G},\mathbb{M}}(\sigma_{A'B'})
& \leq
\sum_i p(i)\,
\mathscr{S}_{\mathcal{G},\mathbb{M}}\left(
(\mathcal{E}_i\otimes\mathcal{F}_i)(\rho_{AB})
\right) \\
& \leq \mathscr{S}_{\mathcal{G},\mathbb{M}}(\rho_{AB}).
\end{aligned}
$$
It follows that all separable states attain the same optimal score in every measurement-fixed game, and that no quantum state attains a lower optimal score. A more subtle question is whether the converse holds: can LOSR convertibility be inferred from optimal game scores alone? The following theorem answers this question in the affirmative.

\begin{thm}\label{thm1}
For any two bipartite states \(\rho_{AB}\in S(\mathcal{H}_A\otimes\mathcal{H}_B)\) and \(\sigma_{A'B'}\in S(\mathcal{H}_{A'}\otimes\mathcal{H}_{B'})\),
$$
\rho_{AB}\succeq\sigma_{A'B'}
\quad\Longleftrightarrow\quad
\rho_{AB}\hookrightarrow\sigma_{A'B'}.
$$
\end{thm}

The proof of Theorem~\ref{thm1} relies on a separation theorem for convex sets and is given in the Supplemental Material~\cite{SuppMaterial}. The restriction to prescribed receiver measurements is essential to this characterization. Transposing the shared state and the receiver's POVMs while conjugating the senders' encoding channels leaves the conditional probabilities unchanged, yielding $\mathscr{S}_{\mathcal{G},\mathbb{M}}(\rho)
=\mathscr{S}_{\mathcal{G},\mathbb{M}^{T}}(\rho^{T})$. If the receiver's measurements are also optimized, a state and its transpose therefore attain the same optimal score in every game. Yet these two states need not be equivalent under LOSR. The resulting scores thus fail to characterize the LOSR preorder~\cite{SuppMaterial}. An immediate consequence of Theorem~\ref{thm1} is the following operational characterization of entanglement in measurement-fixed games.

\begin{cor}\label{cor2}
In any measurement-fixed game $(\mathcal{G},\mathbb{M})$, all separable bipartite states attain the same optimal score, which we denote by $\mathscr{S}_{\mathcal{G},\mathbb{M}}(\mathrm{SEP})$. A bipartite state $\rho_{AB}$ is entangled if and only if there exists a measurement-fixed game $( \mathcal{G},\mathbb{M})$ such that
$$
\mathscr{S}_{\mathcal{G},\mathbb{M}}(\rho_{AB})
>
\mathscr{S}_{\mathcal{G},\mathbb{M}}(\mathrm{SEP}).
$$
\end{cor}

\begin{figure}
    \centering
    \includegraphics[width=0.5\textwidth]{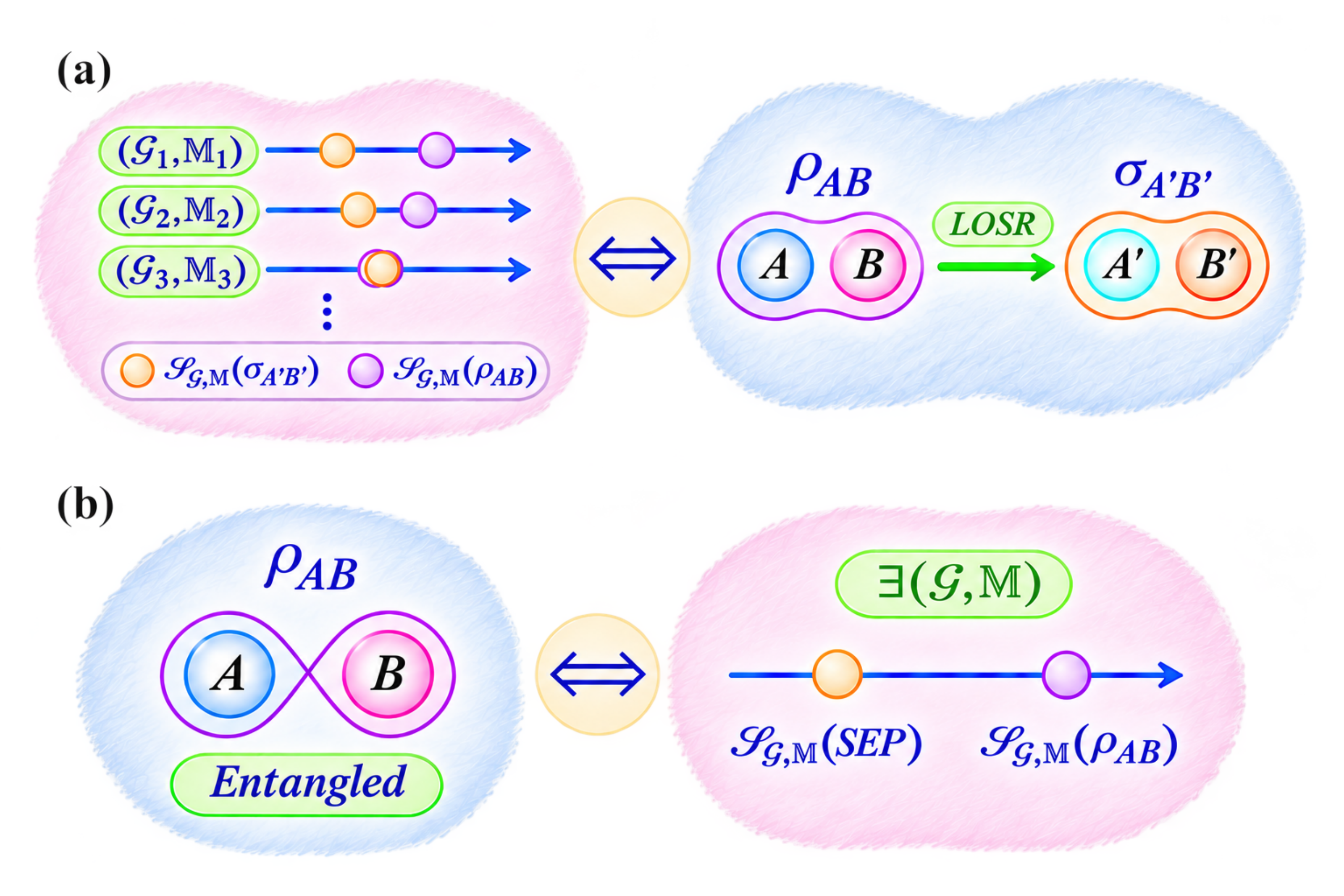}
    \caption{Operational characterization of LOSR convertibility and entanglement. (a) A bipartite state $\rho_{AB}$ can be converted into $\sigma_{A'B'}$ by local operations and shared randomness (LOSR) if and only if $\mathscr{S}_{\mathcal{G},\mathbb{M}}(\rho_{AB})\geq\mathscr{S}_{\mathcal{G},\mathbb{M}}(\sigma_{A'B'})$ for every measurement-fixed game $(\mathcal{G},\mathbb{M})$. Purple and orange markers denote the optimal scores of $\rho_{AB}$ and $\sigma_{A'B'}$, respectively. (b) A bipartite state $\rho_{AB}$ is entangled if and only if there exists a measurement-fixed game $(\mathcal{G},\mathbb{M})$ in which its optimal score (purple) exceeds the separable-state benchmark $\mathscr{S}_{\mathcal{G},\mathbb{M}}(\mathrm{SEP})$ (orange).}
    \label{fig2}
\end{figure}

Indeed, every separable state can be obtained from any bipartite state by LOSR, whereas no entangled state can be obtained from a separable state in this way. By Theorem~\ref{thm1}, all separable states are therefore equivalent under $\succeq$, and every entangled state strictly outperforms them in at least one measurement-fixed game~as shown in Fig.~\ref{fig2}. Thus, entanglement is both necessary and sufficient for an operational advantage over separable states in the class of games considered here. In parallel with Buscemi's characterization of entanglement through semiquantum nonlocal games~\cite{Buscemi}, our results identify LOSR convertibility as the operational preorder underlying the usefulness of entanglement in symmetric prepare-and-measure scenarios. Moreover, the common optimal score of separable states allows us to define an entanglement measure for each measurement-fixed game that is monotonic decreasing under LOSR transformations.

Beyond the operational characterization of entanglement, our results establish a benchmark for entanglement-assisted communication in prepare-and-measure experiments, including photonic implementations of random access codes~\cite{EARAC}. A statistically significant violation of the separable bound $\mathscr{S}_{\mathcal{G},\mathbb{M}}(\mathrm{SEP})$ certifies that shared entanglement is necessary to reproduce the observed performance under the rules of the game. The separable bound also allows us to construct measurement-device-independent entanglement witnesses. While the witnesses constructed in Ref.~\cite{MDIEW} rely on trusted quantum inputs in Buscemi's semiquantum games~\cite{Buscemi}, we consider a witness based on the score of a measurement-fixed game,
$I_{\mathcal{G},\mathbb{M}}[p]=\mathscr{S}_{ \mathcal{G},\mathbb{M}}(\mathrm{SEP})-s_{ \mathcal{G},\mathbb{M}}[p]$,  
where $s_{\mathcal{G},\mathbb{M}}[p]$ denotes the score evaluated from the observed input--output distribution $p$. Since the separable bound holds for arbitrary admissible quantum channel ensembles, $I_{\mathcal{G},\mathbb{M}}[p]<0$ certifies shared entanglement, provided that the preparation and communication constraints are satisfied.

\paragraph*{Detecting entangled isotropic states.}

Theorem~\ref{thm1} characterizes LOSR convertibility in terms of measurement-fixed games, in each of which all separable states attain the same optimal score. We next examine how large the separable bound can be for a given game $\mathcal{G}$ when the receiver's measurements are also optimized.

Ref.~\cite{GamePRXQuantum} has introduced a special symmetric prepare-and-measure task $\mathcal{G}_d$. It was shown that Alice and Bob can achieve this task with certainty if they share a maximally entangled state. The task $\mathcal{G}_d$ is parameterized by an odd prime $d$. Let $\mathbb{Z}_d=\{0,\ldots,d-1\}$, with input sets $\mathcal{X}=\mathcal{Y}=\mathbb{Z}_d^2$, measurement settings $\mathcal{Z}=\{0,\ldots,d\}$, and outcome set $\mathcal{O}=\mathbb{Z}_d$. Alice and Bob independently choose their inputs $x=(x_0,x_1)\in\mathcal{X}$ and $y=(y_0,y_1)\in\mathcal{Y}$, respectively, according to uniform distributions. They then apply the corresponding local quantum channels and send the resulting systems to Charlie. Independently, Charlie chooses a measurement setting $z\in\mathcal{Z}$ uniformly at random and performs the corresponding POVM to obtain an outcome $o$. For each input triple $(x,y,z)$, the winning outcome $o_z$ is given by
\begin{equation}\label{Oz}
    \begin{aligned}
        o_z
        &=x_1+y_1-2z(x_0-y_0)\pmod d,
        &&z\neq d,\\
        o_d
        &=x_0-y_0\pmod d,
        &&z=d.
    \end{aligned}
\end{equation}
The payoff function is $\mathscr{P}(x,y,z,o)=1$ if $o=o_z$ and $0$ otherwise.

For the task \(\mathcal{G}_d\), when Alice and Bob share a bipartite state $\rho_{AB}$, Charlie may choose any joint POVM for each setting \(z\). Therefore optimizing over the Charlie’s measurement family gives rise to the optimal score  
\begin{equation}
\begin{aligned}
    \mathscr{S}_{\mathcal{G}_d}(\rho) & :=\max_{\mathbb M\in\mathfrak M(\mathcal{G}_d)}
\mathscr{S}_{\mathcal{G}_d,\mathbb M}(\rho). \\
    & = \max_{\mathcal{E},\mathcal{F},\mathbb{M}}
    \frac{1}{(d+1)d^4}
    \sum_{x,y,z}
    p(o=o_z\mid x,y,z),
\end{aligned}
\end{equation}
where the maximization is over the admissible quantum channel ensembles $\mathcal E$, $\mathcal F$ and POVMs, with the conditional probabilities given by Eq.~\eqref{CondPro}.

As shown in Ref.~\cite{GamePRXQuantum}, a quantum strategy achieving a score strictly greater than $2/(d+1)$ exists whenever the shared state has a maximally entangled fraction greater than $1/d$. It was further conjectured that the optimal score attainable by separable states cannot exceed $2/(d+1)$, even when Alice and Bob are free to choose their quantum channel ensembles and Charlie his POVMs within the symmetric prepare-and-measure scenario. While the conjecture was proved for $d=3,5,7$ in Ref.~\cite{BoundEntPRL}, Corollary~\ref{cor2} allows us to prove it for every odd prime $d$.

\begin{prop}\label{prop1}
For every odd prime $d$, the optimal score attainable by separable states in the task $\mathcal{G}_d$ is
$$
    \mathscr S_{\mathcal G_d}(\mathrm{SEP}) =\frac{2}{d+1}.
$$
\end{prop}

The proof is given in the Supplemental Material~\cite{SuppMaterial}. The separable bound is attained by a classical protocol, even though the optimization allows arbitrary quantum encodings, shared randomness, and joint measurements by Charlie. Any score exceeding this bound therefore certifies entanglement between the senders under the stated dimension constraint. Together with the encoding strategy of Ref.~\cite{GamePRXQuantum}, our result establishes that $\mathcal{G}_d$ detects every entangled isotropic state in any odd prime dimension.

\paragraph*{Multipartite entanglement and LOSR ordering.}

Our results extend naturally to multipartite systems. An $n$-partite measurement-fixed game is defined analogously to its bipartite counterpart, with the task $\mathcal G$ consisting of an input set $\mathcal{X}^{(j)}$ for each party $j=1,\ldots,n$, together with a measurement-setting set $\mathcal{Z}$ and an output set $\mathcal{O}$ for Charlie, as well as a specified measurement family $\mathbb{M} \in \mathfrak{M}(\mathcal G)$. In the multipartite setting, an LOSR channel takes the form
$$
\mathcal{L}=\sum_i p(i)\,
\mathcal{E}^{(1)}_i\otimes\cdots\otimes\mathcal{E}^{(n)}_i,
$$
where $\{p(i)\}$ is a probability distribution and $\mathcal{E}^{(j)}_i$ is a local quantum channel acting on the $j$th subsystem. The argument used to prove Theorem~\ref{thm1} carries over to the multipartite setting. 

Unlike the bipartite case, multipartite entanglement admits a hierarchy of separability classes. An $n$-partite state $\rho$ is called $k$-separable if it can be written as a convex combination of states, each of which is product with respect to a partitions into at least $k$ groups. We denote the set of all $k$-separable states by $\mathrm{SEP}_k$, with $\mathrm{SEP}_n$ being the set of fully separable states.
 Since any fully separable state can be obtained from any multipartite state by an LOSR channel, all fully separable states are equivalent under the preorder induced by measurement-fixed games. Consequently, Corollary~\ref{cor2} extends to the multipartite setting. In particular, for any $n$-partite measurement-fixed game $(\mathcal{G},\mathbb{M})$, all fully separable states attain the same optimal score, denoted by $\mathscr{S}_{\mathcal{G},\mathbb{M}}(\mathrm{SEP}_n)$. Moreover, an $n$-partite state $\rho$ is entangled (i.e., not fully separable) if and only if there exists an $n$-partite measurement-fixed game $(\mathcal{G},\mathbb{M})$ such that
$$
\mathscr{S}_{\mathcal{G},\mathbb{M}}(\rho)>
\mathscr{S}_{\mathcal{G},\mathbb{M}}(\mathrm{SEP}_n).
$$

A natural question is whether measurement-fixed games can reveal a strict hierarchy of quantum advantages associated with multipartite entanglement. More precisely, can every state that is $k$-separable but not $(k+1)$-separable outperform all $(k+1)$-separable states in some game? The LOSR preorder does not, in general, respect such a hierarchy. By Theorem~\ref{thm1}, a state $\rho$ can outperform all states in $\mathrm{SEP}_{k+1}$ in some measurement-fixed game only if $\rho$ cannot be obtained from any state in $\mathrm{SEP}_{k+1}$ by LOSR. However, not every $k$-separable state satisfies this condition. To illustrate this, consider the four-qubit states
$\rho_{1234} = |\mathrm{GHZ}\rangle\langle\mathrm{GHZ}|_{123} \otimes |0\rangle\langle0|_4$ and $\sigma_{1234} = |\Phi^+\rangle\langle\Phi^+|_{14} \otimes |0\rangle\langle0|_2 \otimes |0\rangle\langle0|_3$,
where $|\mathrm{GHZ}\rangle=(|000\rangle+|111\rangle)/\sqrt2$ and $|\Phi^+\rangle=(|00\rangle+|11\rangle)/\sqrt2$. 
The state $\rho_{1234}$ is $2$-separable but not $3$-separable, whereas $\sigma_{1234}$ is $3$-separable but not fully separable. 
Nevertheless, $\rho_{1234}$ cannot be transformed into $\sigma_{1234}$ by an LOSR channel. 
Indeed, $\rho_{1234}$ is separable across the bipartition $123|4$, whereas $\sigma_{1234}$ is entangled across the same bipartition. 
Such a transformation is impossible because LOSR preserves separability across any fixed bipartition. By Theorem~\ref{thm1}, there is therefore a measurement-fixed game in which $\sigma_{1234}$ achieves a strictly higher optimal score than $\rho_{1234}$. This example demonstrates that the LOSR preorder is not determined solely by the degree of multipartite separability.

\paragraph*{Conclusion.}

We have established an operational characterization of entanglement in symmetric prepare-and-measure scenarios. A bipartite quantum state is at least as useful as another in every measurement-fixed game if and only if the latter can be obtained from the former by an LOSR channel. In particular, every entangled state, including those with bound entanglement, offers a strict advantage over all separable states in some suitably chosen game. This characterization extends to multipartite systems, although the resulting operational preorder is not determined solely by the degree of separability. For a particular prepare-and-measure task, we have also determined the optimal score attainable by separable states in every odd prime dimension, thereby settling the conjecture of Ref.~\cite{GamePRXQuantum}.


A question left open by our results is whether there exists a single measurement-fixed game in which every entangled state outperforms all separable states. This question parallels the search for universal tests of Bell nonlocality~\cite{SingleBell,SingleBellM,BellNLN_ROPP}, but arises in a different operational setting. A further question concerns the quantitative characterization of entanglement through measurement-fixed games. In particular, one may ask whether the maximum score advantage over suitably normalized games can be related to established entanglement measures, thereby giving these measures an operational interpretation in prepare-and-measure scenarios.

\paragraph*{Acknowledgments.} Z.W. thanks James Fullwood for insight discussions. This work is supported by National Natural Science Foundation of China No. 12601223.

\bibliography{references}

\clearpage

\newpage
\appendix

\onecolumngrid

\title{Methods}
\author{testing}

\maketitle
\onecolumngrid

\begin{center}\large \textbf{All Entangled State are Useful in Symmetric Prepare-and-Measure Scenarios} \\
\textbf{--- Supplementary Material ---}\\
\end{center}

\section*{A. Proof of Theorem~\ref{thm1}}

Here we provide the proof of the Theorem~\ref{thm1} in the main text. Since the sufficient part has already been proved in the main text, we only show the necessary part, i.e., $\rho_{AB} \succeq \sigma_{A'B'} \implies \rho_{AB} \hookrightarrow \sigma_{A'B'}$. We prove the claim by contraposition. 

Given a measurement-fixed game $(\mathcal{G},\mathbb{M})$, the optimal score $\mathscr{S}_{\mathcal{G},\mathbb{M}}(\rho_{AB})$ is attained by the local channels $\mathcal{E}_x$ and $\mathcal{F}_y$ performed by Alice and Bob. However, the set of local channels does not form a convex set, in the sense that a convex combination $\lambda (\mathcal{E}_x'\otimes \mathcal{F}_y') + (1-\lambda)(\mathcal{E}_x''\otimes \mathcal{F}_y'')$ cannot be written as $\mathcal{E}_x\otimes \mathcal{F}_y$ in general, where $\mathcal{E}_x, \mathcal{E}_x', \mathcal{E}_x'' \in \mathcal{C}(A \to A')$ and $\mathcal{F}_y, \mathcal{F}_y', \mathcal{F}_y'' \in \mathcal{C}(B \to B')$. Hence, let's denote by $\operatorname{LOSR}(AB\to A'B')$ the set of all LOSR channels. Since the sets $\mathcal{C}(A\to A'), \mathcal{C}(B\to B')$ are compact, their tensor product is also compact. Hence, all LOSR channel form a compact convex set. 

Suppose that
$\rho_{AB}\not\hookrightarrow \sigma_{A'B'}$, i.e., there exists no
LOSR channel transforming $\rho_{AB}$ into $\sigma_{A'B'}$.

Define
\begin{equation}
    \mathcal{S}(\rho_{AB})
    :=
    \left\{
        \mathcal{L}(\rho_{AB})
        \,\middle|\,
        \mathcal{L}\in
        \operatorname{LOSR}(AB\to A'B')
    \right\}.
\end{equation}
Since the set of LOSR channels is compact and convex in finite
dimensions, $\mathcal{S}(\rho_{AB})$ is also compact and convex.
By assumption,
\begin{equation}
    \sigma_{A'B'}\notin\mathcal{S}(\rho_{AB}).
\end{equation}
The separating-hyperplane theorem therefore guarantees the existence
of a Hermitian operator $W$ on $\mathcal{H}_{A'}\otimes\mathcal{H}_{B'}$
such that
\begin{equation}
    \operatorname{Tr}(W\sigma_{A'B'})
    >
    \sup_{\mathcal{L}\in\operatorname{LOSR}(AB\to A'B')}
    \operatorname{Tr}\!\left[
        W\mathcal{L}(\rho_{AB})
    \right].
    \label{eq:separating_witness}
\end{equation}

Let $\lambda_{\min}(W)$ and $\lambda_{\max}(W)$ denote the smallest
and largest eigenvalues of $W$, respectively. Since
Eq.~\eqref{eq:separating_witness} is a strict inequality between
expectation values on quantum states, $W$ cannot be proportional
to the identity. Hence,
$\lambda_{\max}(W)>\lambda_{\min}(W)$.
Define
\begin{equation}
    M
    :=
    \frac{W-\lambda_{\min}(W)\mathds{1}}
    {\lambda_{\max}(W)-\lambda_{\min}(W)}.
    \label{eq:effect_M}
\end{equation}
It follows that $0\leq M\leq\mathds{1}$, and thus
$\{M,\mathds{1}-M\}$ is a valid binary POVM. Since the states
$\sigma_{A'B'}$ and $\mathcal{L}(\rho_{AB})$ have unit trace, the
affine transformation in Eq.~\eqref{eq:effect_M} preserves the
strict inequality in Eq.~\eqref{eq:separating_witness}. Therefore,
\begin{equation}
    \operatorname{Tr}(M\sigma_{A'B'})
    >
    \sup_{\mathcal{L}\in\operatorname{LOSR}(AB\to A'B')}
    \operatorname{Tr}\!\left[
        M\mathcal{L}(\rho_{AB})
    \right].
    \label{eq:separation_effect}
\end{equation}

We now construct a measurement-fixed game $(\mathcal{G},\mathbb M)$ in which Alice and
Bob each have a single possible input, and Charlie performs the fixed binary POVM $\{M,\mathds{1}-M\}$. The payoff is $1$ when the
outcome associated with $M$ occurs and $0$ otherwise. The optimal
score for $\rho_{AB}$ is consequently
\begin{equation}
    \mathscr{S}_{\mathcal{G},\mathbb M}(\rho_{AB})
    =
    \max_{\mathcal{E}_A,\mathcal{F}_B}
    \operatorname{Tr}\!\left[
        M(\mathcal{E}_A\otimes\mathcal{F}_B)(\rho_{AB})
    \right],
    \label{eq:score_rho}
\end{equation}
where $\mathcal{E}_A$ and $\mathcal{F}_B$ range over local quantum
channels from $A$ to $A'$ and from $B$ to $B'$, respectively.

Every LOSR channel can be expressed as a convex combination of
product channels,
\begin{equation}
    \mathcal{L}
    =
    \sum_i p_i\,\mathcal{E}_i\otimes\mathcal{F}_i,
    \qquad
    p_i\geq 0,\quad \sum_i p_i=1.
\end{equation}
Since the objective function is linear in $\mathcal{L}$, maximizing
it over the convex hull of product channels gives the same value as
maximizing it over product channels. Thus,
\begin{equation}
    \mathscr{S}_{\mathcal{G},\mathbb M}(\rho_{AB})
    =
    \sup_{\mathcal{L}\in\operatorname{LOSR}(AB\to A'B')}
    \operatorname{Tr}\!\left[
        M\mathcal{L}(\rho_{AB})
    \right].
    \label{eq:score_equals_losr}
\end{equation}
On the other hand, Alice and Bob can choose identity channels when
the shared state is $\sigma_{A'B'}$. Hence,
\begin{equation}
    \mathscr{S}_{\mathcal{G},\mathbb M}(\sigma_{A'B'})
    \geq \operatorname{Tr}(M\sigma_{A'B'}).
    \label{eq:score_sigma}
\end{equation}
Combining Eqs.~\eqref{eq:separation_effect},
\eqref{eq:score_equals_losr}, and \eqref{eq:score_sigma}, we obtain
\begin{equation}
    \mathscr{S}_{\mathcal{G},\mathbb M}(\rho_{AB})
    <
    \operatorname{Tr}(M\sigma_{A'B'})
    \leq
    \mathscr{S}_{\mathcal{G},\mathbb M}(\sigma_{A'B'}).
\end{equation}
Therefore, there exists a measurement-fixed game $(\mathcal{G},\mathbb M)$ such that
\begin{equation}
    \mathscr{S}_{\mathcal{G},\mathbb M}(\rho_{AB})<\mathscr{S}_{\mathcal{G},\mathbb M}(\sigma_{A'B'}).
\end{equation}
Equivalently, $\rho_{AB}\not\succeq\sigma_{A'B'}$. This proves the
necessity direction by contraposition.
\hfill$\square$

\section*{B. The role of the prescribed receiver measurement.}

Theorem~\ref{thm1} compares states using the same prescribed
receiver POVM family $\mathbb M$ in each game $(\mathcal{G},\mathbb M)$. To see why this prescription matters, consider the score $\max_{\mathbb M} \mathscr{S}_{\mathcal{G},\mathbb M}(\rho)$, which allows the receiver to optimize the measurement separately for each state. We construct two LOSR-incomparable states that attain identical values of this score in every task $\mathcal{G}$.

\begin{prop}
    There exists a two-qubit state $\rho$ such that
\begin{equation}
    \max_{\mathbb M} \mathscr{S}_{\mathcal{G},\mathbb M}(\rho)
    =
    \max_{\mathbb M} \mathscr{S}_{\mathcal{G},\mathbb M}(\rho^T)
    \qquad \text{for every task }\mathcal{G},
    \label{eq:transpose-score-equality}
\end{equation}
while neither $\rho$ nor $\rho^T$ can be converted into the other by LOSR. Here $T$ denotes full transpose in the computational product basis.
\end{prop}
\begin{proof}
For a channel $\mathcal E$ with Kraus operators $\{K_j\}$, let
$\overline{\mathcal E}$ be the channel with Kraus operators
$\{\overline K_j\}$. Given a strategy on $\rho$, use the conjugated
encoding channels and the transposed POVM family on $\rho^T$.
The resulting conditional probabilities satisfy
\begin{align}
    \operatorname{Tr}\!\left[
        M_{o|z}^{T}
        (\overline{\mathcal E}_x\otimes
         \overline{\mathcal F}_y)(\rho^T)
    \right] = 
    \operatorname{Tr}\!\left[
        M_{o|z}
        (\mathcal E_x\otimes\mathcal F_y)(\rho)
    \right].
\end{align}
Both transformations are involutions on the corresponding
strategy sets. Thus
$\mathscr{S}_{\mathcal{G},\mathbb M}(\rho)=\mathscr{S}_{\mathcal{G},\mathbb M^T}(\rho^T)$,
and maximizing over $\mathbb M$ gives
Eq.~\eqref{eq:transpose-score-equality}.

Let $C$ be the two-qubit concurrence, defined on mixed states
by the convex roof of the pure-state concurrence~\cite{concurrence1}.  For qubit channels $\mathcal E$ and $\mathcal F$ with normalized Choi
operators $\mathscr{C}_{\mathcal{E}}$ and $\mathscr{C}_{\mathcal{F}}$, respectively, Ref.~\cite{concurrence2} shows
\begin{equation}
    C\bigl((\mathcal E\otimes\mathcal F)(\rho)\bigr)
    \leq C(\mathscr{C}_{\mathcal{E}})C(\mathscr{C}_{\mathcal{F}})C(\rho)
    \label{eq:transpose-concurrence-contraction}
\end{equation}
for every two-qubit state $\rho$. Now suppose that
$\rho^T=\sum_i p_i(\mathcal E_i\otimes\mathcal F_i)(\rho)$,
with $p_i>0$ and $\sum_i p_i=1$. Since concurrence is convex and complex conjugation preserves the two-qubit concurrence, we have 
\begin{equation}
    C(\rho) = C(\rho^T)
    \leq C(\rho)\sum_i \big[p_i\, C(\mathscr{C}_{\mathcal{E}_i})C(\mathscr{C}_{\mathcal{F}_i}) \big]
    \leq C(\rho).
\end{equation}
If $C(\rho)>0$, equality requires both local channels $\mathcal{E}_i$ and $\mathcal{F}_i$ to be unitary~\cite{concurrence1}. Each output $\omega_i=(\mathcal E_i\otimes\mathcal F_i)(\rho)$ therefore has the same purity as $\rho^T$. Using $\sum_i p_i\omega_i=\rho^T$, we obtain
$$
    \sum_i p_i\|\omega_i-\rho^T\|_2^2
    =
    \sum_i p_i\operatorname{Tr}(\omega_i^2)
    -\operatorname{Tr}\bigl[(\rho^T)^2\bigr]
    =0,
$$
where $\|\cdot\|_2$ is the Hilbert--Schmidt norm. Hence $\omega_i = \rho^T$ for every $i$. An LOSR conversion would therefore imply a local unitary conversion. 

Let $\sigma_X,\sigma_Y,\sigma_Z$ be the Pauli matrices and let
\begin{equation}
    \rho=\frac{1}{4}\left[
        \mathds{1}\otimes \mathds{1}+\frac{1}{10}(\sigma_X+\sigma_Y+\sigma_Z)\otimes \mathds{1}
        +\frac{3}{5} \sigma_X\otimes \sigma_X-\frac{1}{2} \sigma_Y\otimes \sigma_Y
        +\frac{7}{10} \sigma_Z\otimes \sigma_Z
    \right].
    \label{eqtranspose}
\end{equation}
The Bell-diagonal part has eigenvalues
$7/10$, $3/20$, $1/10$, and $1/20$ in the ordered Bell basis
$(\Phi^+,\Phi^-,\Psi^+,\Psi^-)$. The remaining term is traceless
and has operator norm $\sqrt{3}/40<1/20$. Therefore $\rho$ is a
positive-definite density operator. Moreover,
$\langle\Phi^+|\rho|\Phi^+\rangle=7/10$, and both $\rho$ and $\rho^T$ are entangled. Averaging over a pure-state decomposition and taking the infimum
gives $C(\rho^T) = C(\rho)\geq 2\langle\Phi^+|\rho|\Phi^+\rangle-1=2/5>0$.

The state in Eq.~\eqref{eqtranspose} has Alice's Bloch vector $r= (1,1,1)^T/10$ and correlation matrix $D=\operatorname{diag}(3/5,-1/2,7/10)$. Full transpose leaves $D$ invariant and maps $r$ to $r'=(1,-1,1)^T/10$, since $\sigma_Y^T=-\sigma_Y$. A local unitary conversion $\mathcal{U}_A\otimes \mathcal{U}_B$ would induce rotations $R_A,R_B\in\mathrm{SO}(3)$ satisfying
$$
    R_A D R_B^T=D,
    \qquad
    R_A r=r',
$$
where $R_A=R(U_A)$ and $R_B=R(U_B)$, $\mathcal{U}_A(\cdot) = U_A \cdot U_A^\dagger$ and $\mathcal{U}_B(\cdot) = U_B \cdot U_B^\dagger$.

Multiplying the first equality by its transpose gives
\begin{equation}
    D^2
    = (R_A D R_B^T)(R_A D R_B^T)^T
    = R_A D(R_B^T R_B)D R_A^T
    = R_A D^2 R_A^T,
\end{equation}
where we used that $D$ is real and diagonal and that $R_B$
is orthogonal. As $R_A$ is orthogonal, we know that $R_A$ commutes with $D^2$. If $e_i$ is a coordinate vector with $D^2e_i=\lambda_i e_i$, then
$$
    D^2(R_Ae_i)=R_AD^2e_i=\lambda_i R_A e_i.
$$
Since $D^2$ has three distinct eigenvalues, $R_Ae_i$ lies in the one-dimensional eigenspace spanned by $e_i$. Orthogonality gives $R_Ae_i=\varepsilon_i e_i$ with $\varepsilon_i\in\{+1,-1\}$, so
$R_A=\operatorname{diag}(\varepsilon_1,\varepsilon_2,\varepsilon_3)$. All three components of $r$ are nonzero. The equality $R_A r=r'$
therefore fixes $(\varepsilon_1,\varepsilon_2,\varepsilon_3)
=(1,-1,1)$. This matrix has determinant $-1$, contradicting
$R_A\in\mathrm{SO}(3)$. Hence no local unitary maps $\rho$ to
$\rho^T$. Thus no LOSR channel maps $\rho$ to $\rho^T$.
\end{proof}

\section*{C. Proof of Proposition~\ref{prop1}}

We first recall the definition of the task $\mathcal{G}_d$ introduced in the main text. The task is parameterized by an odd prime $d$. Let $\mathbb{Z}_d=\{0,\ldots,d-1\}$, and define the input sets $\mathcal{X}=\mathcal{Y}=\mathbb{Z}_d^2$, the measurement-setting set $\mathcal{Z}=\{0,\ldots,d\}$, and the output set $\mathcal{O}=\mathbb{Z}_d$. Alice and Bob independently choose their inputs $x=(x_0,x_1)\in\mathcal{X}$ and $y=(y_0,y_1)\in\mathcal{Y}$ uniformly at random and send their respective systems to Charlie. Charlie independently chooses a measurement setting $z\in\mathcal{Z}$ uniformly at random and performs the POVM $\{M_{o|z}\}_{o\in\mathcal{O}}$.

For each input triple $(x,y,z)$, the winning output is defined as
\begin{equation}
    \begin{aligned}
        o_z
        &=x_1+y_1-2z(x_0-y_0)\pmod d,
        && z\neq d,\\
        o_d
        &=x_0-y_0\pmod d, && z = d\,.
    \end{aligned}
\end{equation}
The payoff function is $\mathscr{P}(x,y,z,o)=1$ if $o=o_z$ and zero otherwise. For a shared bipartite state $\rho_{AB}$, the optimal score is
\begin{equation}
    \mathscr{S}_{\mathcal{G}_d}(\rho_{AB}) = \max_{\mathbb{M} \in \mathfrak{M}(\mathcal{G}_d)} \mathscr{S}_{\mathcal{G}_d,\mathbb M}(\rho_{AB}) 
    =
    \max_{\{\mathcal{E}_x\},\{\mathcal{F}_y\},\{M_{o|z}\}}
    \frac{1}{(d+1)d^4}
    \sum_{x,y,z}
    \operatorname{Tr}\!\left[
    (\mathcal{E}_x\otimes\mathcal{F}_y)(\rho_{AB})
    M_{o_z|z}
    \right].
\end{equation}

Fix an admissible receiver POVM family \(\mathbb M=\{M_{o|z}\}\). For any encoding strategy, a separable shared state \(\sum_i q_i\,\tau_A^{(i)}\otimes\tau_B^{(i)}\) gives a convex combination of the scores obtained from its product components. Each component produces two local ensembles of \(d\)-dimensional states. Conversely, the senders can realize any such pair of ensembles using discard-and-prepare channels conditioned on their classical inputs. Thus
\begin{equation}
  \mathscr{S}_{\mathcal{G}_d,\mathbb M}(\mathrm{SEP})
  =\max_{\{\rho_x\},\{\sigma_y\}}  \mathcal{P}_{\mathrm{win}}(\{\rho_x\},\{\sigma_y\},\mathbb M),
  \qquad
  \mathcal{P}_{\mathrm{win}} = 
    \frac{1}{(d+1)d^4}
    \sum_{x,y,z}
    \operatorname{Tr}\Big[
       (\rho_x\otimes\sigma_y) M_{o_z|z}
    \Big]\,.
\end{equation}
The maximization ranges over all local density operators $\rho_x$ and $\sigma_y$. We keep these preparations and $\mathbb M$ fixed while bounding $\mathcal{P}_{\mathrm{win}}$.

Let $o_z(x,y)=a_z(x)+b_z(y)$ over $\F_d$, where
\begin{align}
 a_z(x)&=\begin{cases}x_1-2zx_0,&z\neq d,\\x_0,&z=d,\end{cases}
 &
 b_z(y)&=\begin{cases}y_1+2zy_0,&z\neq d,\\-y_0,&z=d.\end{cases}
 \label{eq:ab}
\end{align}
Let $\omega=e^{2\pi i/d}$ be a $d$-th unit root. For $t\in\F_d$, denote
\begin{equation}
\begin{aligned}
 A_{z,t}&=\frac{1}{d^2}\sum_{x\in\F_d^2}
                 \omega^{-t a_z(x)}\rho_x, \quad
 B_{z,t}&=\frac{1}{d^2}\sum_{y\in\F_d^2}
                 \omega^{-t b_z(y)}\sigma_y, \quad
 V_{z,t}&=\sum_{o\in\F_d}\omega^{to}M_{o|z}. 
\end{aligned}
\end{equation}
\begin{lem}
    Given two classes of local operators $\{\rho_x\}$ and $\{\sigma_y\}$ and a family of POVMs $\mathbb M = \{M_{o|z}\}_{o,z}$, the corresponding average success probability $\mathcal{P}_{\mathrm{win}}$ can be bounded above as
    \begin{equation}
        \mathcal{P}_{\mathrm{win}}
  \le \frac1d+\frac{1}{d+1}
  \left(\sum_z\sum_{t\ne0}\|A_{z,t}\|_2^2\right)^{1/2}
  \left(\sum_z\sum_{t\ne0}\|B_{z,t}\|_2^2\right)^{1/2}.
    \end{equation}
\end{lem}
\begin{proof}
Using the finite Fourier identity
$\delta_{o,s}=\frac1d\sum_{t\in\F_d}\omega^{t(o-s)}$ and $M_{o_z|z} = \delta_{o,o_z} V_{z,t}$, the score $\mathcal{P}_{\mathrm{win}}(\{\rho_x\},\{\sigma_y\},\mathbb M)$ is given by
\begin{equation}
 \label{eq:FourierScore}
 \begin{aligned}
    \mathcal{P}_{\mathrm{win}}(\{\rho_x\},\{\sigma_y\},\mathbb M) & = \frac{1}{d^4(d+1)}
 \sum_{x,y\in\F_d^2}\sum_{z=0}^d
 \Tr\!\left[(\rho_x\otimes\sigma_y)M_{o_z|z}\right]\\
     & = \frac{1}{d(d+1)}\sum_{z=0}^{d}\sum_{t\in\F_d}
 \Tr\!\left[(A_{z,t}\otimes B_{z,t})V_{z,t}\right].
 \end{aligned}
\end{equation}
Indeed, expanding the right-hand side and summing over $t$ yields $\delta_{o,o_z}$ for each $x,y,z,o$.

For $t=0$ we have
\begin{equation}
 A_{z,0} = \frac1{d^2}\sum_x\rho_x,\quad
 B_{z,0} = \frac1{d^2}\sum_y\sigma_y,\quad
 V_{z,0}=\mathds{1}_{d^2}.
\end{equation}
Since $\Tr A_{z,0} = \Tr B_{z,0} = 1$, each $z$ contributes
one to the $t=0$ term in Eq.~\eqref{eq:FourierScore}. Thus
\begin{equation}
 \label{eq:nonzero}
 \mathcal{P}_{\mathrm{win}}(\{\rho_x\},\{\sigma_y\},\mathbb M)  =\frac{1}{d}+
 \frac{1}{d(d+1)}\sum_{z=0}^{d}\sum_{t=1}^{d-1}
 \Tr\!\left[(A_{z,t}\otimes B_{z,t})V_{z,t}\right].
\end{equation}
For a fixed $z$, define the isometry
\begin{equation}
 W_z:\mathbb C^{d^2}\longrightarrow
 \mathbb C^{d^2}\otimes\mathbb C^d,\qquad
 W_z|v\rangle=\sum_{o\in\F_d}M_{o|z}^{1/2}|v\rangle\otimes|o\rangle.
\end{equation}
Indeed, $W_z^\dagger W_z=\sum_oM_{o|z}=\mathds{1}_{d^2}$.
Writing $U_t=\sum_o\omega^{to}|o\rangle\langle o|$, which is
unitary, we obtain
\begin{equation}
 V_{z,t}=W_z^\dagger(\mathds{1}_{d^2}\otimes U_t)W_z,
 \qquad \| V_{z,t}\|_\infty\leq 1.
\end{equation}
By trace duality, multiplicativity of the trace norm, and
$\|{X}\|_1\leq\sqrt d\,\|{X}\|_2$ for $d\times d$ matrices,
\begin{align}
 \bigl|\Tr[(A_{z,t}\otimes B_{z,t})V_{z,t}]\bigr| \leq\|A_{z,t}\otimes B_{z,t}\|_1\|V_{z,t}\|_\infty \leq\|A_{z,t}\|_1\|B_{z,t}\|_1 \leq d\,\|A_{z,t}\|_2\|B_{z,t}\|_2.
 \label{eq:Holder}
\end{align}
Here $\|X\|_2^2=\Tr(X^\dagger X)$.
Combining Eq.~\eqref{eq:nonzero} with the Cauchy--Schwarz inequality gives
\begin{equation}\label{eq:CS}
\begin{aligned}
  \mathcal{P}_{\mathrm{win}}(\{\rho_x\},\{\sigma_y\},\mathbb M) &\leq\frac1d+\frac1{d+1}
     \sum_{z=0}^{d}\sum_{t=1}^{d-1}
     \|A_{z,t}\|_2\|B_{z,t}\|_2\\
 &\leq\frac1d+\frac1{d+1}
     \left(\sum_z \sum_{t\neq0}\|A_{z,t}\|_2^2\right)^{1/2}
     \left(\sum_z \sum_{t\neq0}\|B_{z,t}\|_2^2\right)^{1/2}.
\end{aligned}  
\end{equation}
\end{proof}

\begin{thm}
For arbitrary density matrices $\rho_x,\sigma_y\in\mathcal D(\mathbb C^d)$
and arbitrary POVMs $\mathbb{M} = \{M_{o|z}\}$,
\begin{equation}
 \label{eq:score}
 \mathscr{S}_{\mathcal{G}_d}(\mathrm{SEP}) = \max_{\mathbb{M}\in \mathfrak{M}(\mathcal{G}_d)} \mathscr{S}_{\mathcal{G}_d,\mathbb M}(\mathrm{SEP}) =\frac{2}{d+1}.
\end{equation}
\end{thm}

\begin{proof}
    
Define the operator-valued Fourier transform
\begin{equation}
 \widehat\rho(k)=\frac1{d^2}\sum_{x\in\F_d^2}
          \omega^{-k\cdot x}\rho_x,
 \qquad k=(k_0,k_1)\in\F_d^2,
\end{equation}
where $k\cdot x=k_0x_0+k_1x_1$. We have $A_{z,t}=\widehat\rho(t\alpha_z)$ with $\alpha_z=(-2z,1)$ if $z\neq d$ and $\alpha_z = (1,0)$ if $z=d$.

Because $d$ is odd, $2$ is invertible in $\F_d$.
As $z$ runs through $0,\ldots,d-1$ and $t\neq0$,
the vectors $t(-2z,1)$ enumerate all $(k_0,k_1)$ with $k_1\neq0$,
each exactly once. The remaining vectors $t(1,0)$ enumerate
all nonzero $(k_0,0)$. Consequently,
\begin{equation}
 \label{eq:enumerate}
 \sum_{z=0}^d\sum_{t=1}^{d-1} \|A_{z,t}\|_2^2
 =\sum_{k\in\F_d^2\setminus\{0\}}\|\widehat\rho(k)\|_2^2.
\end{equation}

Orthogonality of characters of $\F_d^2$ gives
\begin{equation}
 \sum_{k\in\F_d^2}\omega^{k\cdot(x-x')}
 =d^2\delta_{x,x'}.
\end{equation}
Expanding the Hilbert-Schmidt norm and applying this identity,
we obtain the operator-valued Parseval equality
\begin{align}
 \sum_{k\in\F_d^2}\|\widehat\rho(k)\|_2^2 =\frac1{d^4}\sum_{x,x'}\Tr(\rho_x\rho_{x'}) \sum_{k\in\F_d^2}\omega^{k\cdot(x-x')} =\frac1{d^2}\sum_x\Tr(\rho_x^2)\leq1.
 \label{eq:Parseval}
\end{align}
Moreover, $\widehat\rho(0)=\frac{1}{d^2}\sum_x\rho_x$ is a density operator
on $\mathbb C^d$ and therefore
$\Tr(\widehat\rho(0)^2)\geq \frac1d.$

Removing the zero-frequency term from Eq.~\eqref{eq:Parseval}
and using Eq.~\eqref{eq:enumerate}, we find
\begin{equation}
 \label{eq:A-bound}
 \sum_{z=0}^d \sum_{t\neq0}\|A_{z,t}\|_2^2
 =\frac1{d^2}\sum_x\Tr(\rho_x^2)-\Tr(\widehat\rho(0)^2)
 \leq1-\frac1d.
\end{equation}
The same reasoning applies to Bob. Indeed,
$B_{z,t}=\widehat\sigma(t\beta_z)$ with
$\beta_z=(2z,1)$ for $z\neq d$ and $\beta_d=(-1,0)$;
these vectors likewise enumerate all nonzero frequencies.
Hence
\begin{equation}
 \label{eq:B-bound}
 \sum_z \sum_{t\neq0}\|B_{z,t}\|_2^2\leq1-\frac1d.
\end{equation}
Substituting Eqs.~\eqref{eq:A-bound} and \eqref{eq:B-bound}
into Eq.~\eqref{eq:CS}, we conclude that
\begin{equation}
 \mathcal{P}_{\mathrm{win}}(\{\rho_x\},\{\sigma_y\},\mathbb M) \leq\frac1d+\frac1{d+1}\left(1-\frac1d\right)
 =\frac{2}{d+1}.
 \label{eq:upper}
\end{equation}
This bound holds for every family of preparations $\{\rho_x\}, \{\sigma_y\}$ and every family
of POVMs $\mathbb M$, so it holds after optimization.

To show tightness, let $\{|j\rangle:j\in\F_d\}$ be an orthonormal
basis of $\mathbb C^d$, and choose pure preparations
\begin{equation}
 \rho_{(x_0,x_1)}=|x_0\rangle\langle x_0|,
 \qquad
 \sigma_{(y_0,y_1)}=|y_0\rangle\langle y_0|.
\end{equation}
For $z=d$, Charlie measures in the product computational basis
and outputs $o=x_0-y_0$, corresponding to the POVM
\begin{equation}
 M_{o|d}=\sum_{a,b\in\F_d\, :\,a-b=o}
  |a\rangle\langle a|\otimes|b\rangle\langle b|.
\end{equation}
For every $z=0,\ldots,d-1$, he guesses uniformly at random,
which corresponds to the valid POVM
\begin{equation}
 M_{o|z}=\frac1d\mathds{1}_{d^2}, \qquad o\in\F_d.
\end{equation}
He succeeds with probability one when $z=d$ and with probability
$1/d$ for each of the other $d$ settings. Since $z$ is uniform,
\begin{equation}
 \mathscr{S}_{\mathcal{G}_d}(\mathrm{SEP})\geq\frac1{d+1}\left(1+d\cdot\frac1d\right)
 =\frac2{d+1}.
\end{equation}
Together with Eq.~\eqref{eq:upper}, this proves the theorem.
\end{proof}

\end{document}